\documentclass[prl,aps,superscriptaddress,twocolumn,floatfix,notitlepage,longbibliography]{revtex4-2}

\usepackage{amsmath}
\usepackage{amsfonts}
\usepackage{amssymb}
\usepackage{bm}
\usepackage{mathrsfs}
\usepackage{graphicx}
\DeclareGraphicsExtensions{.png,.pdf}
\usepackage{color}
\usepackage{xcolor}
\usepackage{tikz}
\usetikzlibrary{decorations.pathreplacing}
\newcommand{\thinbrace}[1]{\mathop{\tikz[baseline=(n.base)]{%
  \node[inner sep=0pt,outer sep=0pt,minimum width=7pt](n){$\displaystyle #1$};
  \draw[line width=.35pt,decorate,decoration={brace,amplitude=2.3pt}]
    ([yshift=1.5pt]n.north west)--([yshift=1.5pt]n.north east);}}\limits}
\usepackage{stmaryrd}
\usepackage{laussy}
\usepackage{url}
\usepackage[colorlinks, linkcolor=magenta, citecolor=magenta, urlcolor=blue]{hyperref}

\usepackage[normalem]{ulem}

\begin{document}

\title{Azimuthal Hanbury Brown--Twiss effect}

\author{Panagiotis~S.~Karavelas}
\affiliation{Department of Physics, School of Science, Westlake University, Hangzhou 310014, China}
\affiliation{IESL and Center for Quantum Science and Technologies, FORTH, 70013 Heraklion, Greece}
\author{Alexandros~Spiliotis}
\email[Corresponding author: ]{alexkspiliotis@westlake.edu.cn}
\affiliation{Department of Physics, School of Science, Westlake University, Hangzhou 310014, China}
\author{Jacob~Ngaha}
\affiliation{Instituto de Ciencia de Materiales de Madrid ICMM-CSIC, 28049 Madrid, Spain}
\author{Daniel~E.~Salazar}
\affiliation{Instituto de Ciencia de Materiales de Madrid ICMM-CSIC, 28049 Madrid, Spain}
\author{Natalia~Armaou}
\affiliation{Department of Physics, School of Science, Westlake University, Hangzhou 310014, China}
\author{Pavlos~G.~Savvidis}
\email[Corresponding author: ]{p.savvidis@westlake.edu.cn}
\affiliation{Department of Physics, School of Science, Westlake University, Hangzhou 310014, China}
\affiliation{IESL and Center for Quantum Science and Technologies, FORTH, 70013 Heraklion, Greece}
\author{Fabrice P.~Laussy}
\email[Corresponding author: ]{fabrice.laussy@gmail.com}
\affiliation{Instituto de Ciencia de Materiales de Madrid ICMM-CSIC, 28049 Madrid, Spain}

\date{\today}

\begin{abstract}
  We provide a comprehensive description of the founding effect of
  quantum optics---the Hanbury Brown--Twiss (HBT) effect of photon
  bunching from thermal light---in terms of a coalition of statistical
  confounders, as opposed to the textbook picture of bosonic
  correlations. Relying on the rich topology of vortices, we do so for
  the particular case of angular correlations of photons detected on
  the rim of a donut produced by admixing optical vortices of varying
  orbital angular momentum. This leads us to express the Azimuthal HBT
  (AHBT) as a product of its Harsanyi dividends, i.e., identifying
  synergies in correlations played as a cooperative but classical
  game.
\end{abstract}

\maketitle

The Hanbury Brown--Twiss (HBT) effect~\cite{hanburybrown56a} describes
how photons tend to be detected together.  This counter-intuitive
effect for independent particles left a lasting impression that bosons
are intrinsically quantum objects with mysterious properties such as
coalescence, bosonic stimulation or photon bunching. Yet, correlations
in thermal light have not been put through the same scrutiny as
nonlocal entanglement~\cite{thebigbelltestcollaboration18a} to exclude
more mundane explanations such as unfair
sampling~\cite{pearle70a,giustina13a}, selection bias~\cite{price21a},
post-selection~\cite{aerts99a}, freedom of choice~\cite{scheidl10a},
collapse locality loophole~\cite{kent05a}, finite
statistics~\cite{elkouss16a}, time-dependent hidden
variables~\cite{hess01a}, fine tuning~\cite{wood15a} and still others
or in combinations~\cite{shalm15a} (see Ref.~\cite{larsson14a} for a
review). Quantum states of light such as bi-photons are genuinely
correlated and their quantum-electrodynamics description still serves
as the basis for explaining the HBT effect~\cite{fano61a}.  It is,
however, well known that thermal light is a classical
object~\cite{sudarshan63a}, so the question of its quantum
correlations was revived only when forced onto the interpretation,
most prominently in ghost imaging, first conceived for entangled
photons~\cite{pittman95a,abouraddy01a} but then reproduced with a
classical source~\cite{bennink02a} and thermal
light~\cite{valencia05a}. This has elicited considerable
controversy~\cite{scarcelli06a,gatti07a} and claims of quantum effects
from thermal light are still made~\cite{ragy12a,deng19a}.  Yet, ghost
images are obtained without computing any correlation, by averaging
the reference frames according to the intensity behind the
object~\cite{luo12a}, and the HBT effect has been observed with
two-photon interference made impossible~\cite{bai17a}. While both
point to a purely statistical origin of thermal correlations, their
precise nature remains unresolved.

In this Letter, we settle this question by providing a comprehensive
mapping of all-order correlations of thermal light, identifying not
only the factors responsible for the phenomenon but also their
interplay and synergies.  Our starting point is that boson
correlations in classical light have more to do with pure statistics
than with physics or optics~\cite{salazar26a}, the same effect being
familiar in disciplines such as medicine~\cite{julious94a}, social
sciences~\cite{bickel75a}, or just plain statistics~(jury
composition~\cite{westbrooke98a}, pooling~\cite{yule03a},
sport~\cite{pavlides09a}, telephone traffic~\cite{avramidis04a}, work
absences~\cite{froggatt70a}, etc.) Namely, it is a variant of the
well-known (outside Physics) Simpson's paradox~\cite{simpson51a},
which produces spurious correlations from sampling heterogeneous
ensembles.  This statistical phenomenon was first described by Pearson \emph{et al.}~\cite{pearson99a} %
as heterogeneity not only distorting the intrinsic correlations from
its sub-groups, but also spontaneously producing spurious ones. The
central role of this paradox in quantum mechanics has been overlooked,
apart from a few purposely designed implementations~\cite{paris12a}.
Here, we generalize Pearson \emph{et al.}'s argument to~$n$
variables~$x_j$ ($n$ intensities) and adapt it to quantum optical
Glauber correlations~$g^{(n)}$. This yields (derivation in the End
Matter~\ref{sec:0myAN}):
\begin{equation}
\label{eq:0lASF}
g^{(n)}-1=\sum_iW_i\bigl(g^{(n)}_i-1\bigr)+\Bigl(\sum_iW_i-1\Bigr)\,,
\end{equation}
for homogeneous sub-groups~$i$ (each of size~$N_i$) of the whole
heterogeneous ensemble (of size~$N=\sum_iN_i$), each with its own
intrinsic $n$-th order correlations~$g^{(n)}_i$, that contribute to
the whole through the weights
\begin{equation}
\label{eq:0lD2G}
	W_i\equiv\frac{N_i}N\prod_{j=1}^n\frac{\langle x_j\rangle_i}{\langle x_j\rangle}\,,
\end{equation}
with~$\langle x_j\rangle$ the mean of~$x_j$ over the whole ensemble
and~$\langle x_j\rangle_i$ over the sub-group~$i$. The
weight~Eq.~(\ref{eq:0lD2G}) embodies Simpson's paradox since intuition
relies on
$\sum_i\frac{N_i}{N}\frac{\langle x_j\rangle_i}{\langle
  x_j\rangle}=1$, which is true for all~$j$, while correlations as per
Eq.~(\ref{eq:0lASF}) rely on $\sum_iW_i$, the average of the product
of these~$n$ ratios. This can differ from unity, in which case the
extra term on the right-hand side---spurious correlations as
identified by Pearson---contributes to correlations, even
if~$g_i^{(n)}=1$ for all~$i$ and~$n$, i.e., without any correlation
inside any sub-group. Then~$g^{(n)}=\sum_iW_i$ and the correlations
are entirely spurious.  While this is seldom the case in social and
medical sciences~\cite{mittal91a}, where the paradox takes the general
form $g^{(n)}=\sum_iW_ig_i^{(n)}$ with the $g^{(n)}_i$ reversing the
type of correlations (below vs above unity for Glauber's correlators,
or vice versa), the emergence of correlations is what happens for
thermal light~\cite{salazar26a}, in which case a statistical effect is
mistaken for a physical one.

\begin{figure}[tb]
  \centering
  \includegraphics[width=\linewidth]{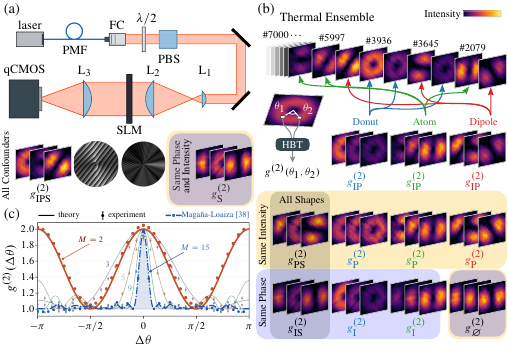}
  \caption{(a)~Experimental setup. A laser, filtered by a
  polarization-maintaining fiber~(PMF) and collimated~(FC), is polarized
  by a half-wave plate~($\lambda/2$) for power control and a polarizing
  beamsplitter~(PBS), and expanded by a telescope~(L$_1$, L$_2$) onto a
  phase-only spatial light modulator~(SLM). The SLM displays one hologram
  per frame (examples of such masks are shown below it), with thermal amplitudes for all the modes, which interfere
  in the focal plane of the lens~L$_3$, where a qCMOS camera records a
  single shot.
    (c)~Azimuthal HBT effect of
    multimode thermal light: the peak narrows as the number~$M$ of
    modes increases from~3 to~15 and singles out as an autocorrelation
    peak only (dots, experiment; lines, theory; dashed-dotted: $M=15$,
    the case of Maga\~na-Loaiza \emph{et
      al.}~Ref.~\cite{maganaloaiza16a}). (b)~Stratifications of the
    thermal ensemble into homogeneous sub-ensembles, removing the
    shape confounder~S---with the donut ($a_0=0$), the atom
    ($a_0=1/\sqrt6$) and the dipole ($a_0=\tfrac12$) as particular
    cases---the intensity~I [shown for dipoles and donuts] and the
    phase~P [shown for atoms]. Consequently, the dipole case shows
    random phase coherent state (RPCS) and the donut case shows uncorrelated light.}
  \label{fig:0iKNK}
\end{figure}

The effect is best visualized through literal images acquired by, in
our case, a photon-number-resolving camera (here in its normal area
mode) which can be exposed to a
single realization of the source.  We emulate a pseudothermal source
with a single phase-only SLM: for each frame, we draw the complex
amplitude $\alpha_\ell$ of each mode from a thermal state, i.e., with
an exponentially distributed intensity~$|\alpha_\ell|^2$ and a uniform
phase, giving one realization of the thermal
field~\cite{martienssen64a}. The encoding of Bolduc \emph{et
  al.}~\cite{bolduc13a,davis99a} imprints both the amplitude and the
phase, so that a single hologram carries all the modes, which
interfere at the focal plane.  The modes are photonic
vortices~\cite{allen92a}, which have a simple yet nontrivial topology
that gives enough room for a complete expression of the mechanism. The
ring of a conventional Laguerre--Gaussian mode grows with its charge, so that modes of different~$|\ell|$ overlap, and
thus interfere, poorly on the camera. To superimpose many modes, we
use perfect vortices~\cite{ostrovsky13a,vaity15a}, whose ring has
nearly the same radius for every~$\ell$, including~$\ell=0$ (End
Matter~\ref{sec:0mRGQ}).  In the simplest, polar-symmetric case of two
interfering Laguerre--Gaussian beams of opposite
circulations~$\ell=\pm1$, correlations are in the angles and thus give
an azimuthal, i.e., angular, version of the HBT effect, which could
also be interpreted as Simpson's paradox in any of its other
realizations (e.g., in time~\cite{rebka57a,morgan66a},
space~\cite{hanburybrown56a,martienssen64a},
polarization~\cite{twiss59a,scarl68a},
frequency~\cite{silva16a,ferrantini25a}).  Angular correlations of
photonic vortices have been studied in relation to EPR
correlations~\cite{jack09a,jha10a,leach10a}, but also in engineered
classical cases, similar to ours but with layers of high angular
momentum~\cite{ye22b}, and their theoretical treatments are gaining
attention~\cite{arXiv_laatikainen26a}.  The azimuthal HBT itself in
its purest form of Glauber two-photon correlations of angles
$g^{(2)}(\theta_1,\theta_2)\equiv{\langle{:}\hat n(\theta_1)\hat
  n(\theta_2){:}\rangle}\big/{\langle\hat
  n(\theta_1)\rangle\langle\hat n(\theta_2)\rangle}$ was first
reported by Maga{\~n}a-Loaiza \emph{et al.}~\cite{maganaloaiza16a} who
observed an autocorrelation peak in the angular-position correlation
of pseudothermal light (cf. Fig.~4B of Ref.~\cite{maganaloaiza16a},
reproduced in our own experiment as the dashed-dotted filled line in
Fig.~\ref{fig:0iKNK}(c)).  This is the expected boson bunching:
photons cluster together, with an excess~$g^{(2)}(0)=2$ and become
uncorrelated outside of their coherence window. This is a particular
case for a beam with a broad spectral structure, involving many modes
and a spread of orbital angular momentum, with
$g^{(2)}(\Delta\theta)=1+|\gamma(\Delta\theta)|^2$ where
$\gamma(\Delta\theta)\equiv{\sum_\ell n_\ell
  e^{i\ell\Delta\theta}}/{\sum_\ell n_\ell}$
for $\Delta\theta\equiv\theta_2-\theta_1$.  Another azimuthal HBT
effect is obtained in the opposite limit where only two modes are
involved, e.g., two values of~$\ell$, with a
separation~$\Delta\ell\equiv|\ell_2-\ell_1|$. In this case, in
addition to the autocorrelation peak, there are revivals of the
coincidences for cross-correlations, including of the most distant
photons~for even~$\Delta\ell$, i.e., at~$\Delta\theta=\pi$ where the
photons are opposed on the vortex's
rim~\cite{arXiv_zubizarretacasalengua24a}.  In this case, the
azimuthal correlation has
$\gamma(\Delta\theta)=e^{i(\ell_1+\ell_2)\Delta\theta/2}\cos(\Delta\ell\Delta\theta/2)$
and
\begin{equation}
  \label{eq:0SlD2}
  g^{(2)}_{\rm 2th}(\Delta\theta)=1+\cos^2(\Delta\ell\Delta\theta/2)
\end{equation}
as shown in Fig.~\ref{fig:0iKNK}(c), with other cases in between (thin
lines).  In the quantum interpretation of the
phenomenon~\cite{fano61a}, the second peak is due to the constructive
interference of the probability amplitudes, as photons are in phase
and of matching amplitude. In Purcell's terms~\cite{purcell56a}, they
are there ``in the same quantum state'', and their interference gives
the ``abnormal'' fluctuations of bosons.  The purely classical
interpretation is of an entirely different character: photons are
uncorrelated and are detected independently \emph{but} from a
fluctuating geometry, namely, from the intensity
profile~$I(\mathbf{r})$, with
$\mathbf{r}\equiv r\cos\theta\hat\imath+r\sin\theta\hat\jmath$, where
the angular part fluctuates from realization to realization,
as~$I(\theta)=\mathscr{I}\bigl[1+2a\cos(\Delta\ell\,\theta-\phi)\bigr]$~\cite{salazar26a},
with three factors fluctuating from measurement to measurement, which
act as confounders for the statistical ensemble: the intensity~I, here
quantified by~$\mathscr{I}$, the contrast (or shape S) of the dipole
quantified by~$a$, and its orientation (or phase P) described
by~$\phi$.  These confounders split the ensemble into homogeneous
sub-groups~$i$ of Eqs.~(\ref{eq:0lASF}--\ref{eq:0lD2G}), as shown in
Fig.~\ref{fig:0iKNK}(b). For classical light, only the second sum
contributes, as $g_i^{(n)}=1$ for all~$i$, and by assuming that
photons are detected from the donut produced by averaging out the
heterogeneous profiles, thermal correlations $g^{(n)}=n!$ are
produced~\cite{salazar26a}.  With
$\langle x_j\rangle_i=\eta_j\,I_i(\theta_j)$ ($\eta_j$ the efficiency
of the detector~$j$ at the angle~$\theta_j$), and denoting
by~$\mathbb{E}_T[f]\equiv\frac1N\sum_iN_i\,f_i$ the average over the
confounders that fluctuate, gathered in the
set~$T\subseteq\{\mathrm I,\mathrm P,\mathrm S\}$, the efficiencies
cancel and we can rewrite Eqs.~(\ref{eq:0lASF}--\ref{eq:0lD2G}) in a
particularly transparent and intuitive description of Glauber
correlators in the absence of intrinsic (quantum) correlations, that
pins its origin to statistical confounders:
\begin{equation}
  \label{eq:0hidi}
  g^{(n)}_T(\theta_1,\dots,\theta_n)=\frac{\mathbb{E}_T\bigl[\prod_{j=1}^nI(\theta_j)\bigr]}{\prod_{j=1}^n\mathbb{E}_T\bigl[I(\theta_j)\bigr]}\,.
\end{equation}
The simplest theory of thermal fluctuations is that of chaotic light
by Glauber and Sudarshan which we recall in the End
Matter~\ref{sec:0mwID}.  If all three confounding factors~I, P and
S fluctuate, Eq.~(\ref{eq:0hidi}) recovers the thermal
case~Eq.~(\ref{eq:0SlD2}), which is now explained in purely statistical
terms as opposed to the orthodox description in terms of a density
matrix (End Matter).  We now consider what happens if $T$ is a proper
subset of~$\{\mathrm I,\mathrm P,\mathrm S\}$, i.e., we keep the
intensity constant at~$\mathscr{I}_0$, the phase pinned at~$\phi_0$
and/or the shape frozen at a contrast~$a_0$.  From
Eq.~(\ref{eq:0hidi}), it is a simple calculation for any number of
photons at any angles. The eight possible combinations of the
confounding factors yield:
\begin{equation}
  \label{eq:0hcmv}
  \begin{gathered}
    g^{(n)}_\varnothing=1\,,\quad
    g^{(n)}_{\mathrm I}=\frac{(n+1)!}{2^n}\,,\quad
    g^{(n)}_{\mathrm P}=1+2\sum_{p\ge1}a_0^{2p}D_p\,,\\
    g^{(n)}_{\mathrm S}=\frac{\sum_k2^km_k\,e_k(c)}{\prod_j(1+2m_1c_j)}\,,\quad
    g^{(n)}_{\mathrm{PS}}=1+2\sum_{p\ge1}m_{2p}D_p\,,\\
    g^{(n)}_{\mathrm{IP}}=g^{(n)}_{\mathrm I}g^{(n)}_{\mathrm P}\,,\quad
    g^{(n)}_{\mathrm{IS}}=g^{(n)}_{\mathrm I}g^{(n)}_{\mathrm S}\,,\quad
    g^{(n)}_{\mathrm{IPS}}=g^{(n)}_{\mathrm I}g^{(n)}_{\mathrm{PS}}\,,
  \end{gathered}
\end{equation}
where
$D_p\equiv\sum_{\{A,B\}}\cos\bigl[\Delta\ell\bigl(\sum_{i\in
  A}\theta_i-\sum_{j\in B}\theta_j\bigr)\bigr]$ sums over the pairs of
disjoint sets of $p$~photons each,
$m_k\equiv\mathbb{E}[a^k]=\Gamma(\tfrac k2+1)^2/\Gamma(k+2)$ are the
moments of the contrast, i.e., $m_1=\pi/8$, $m_2=1/6$, etc.,
$c_j\equiv\cos(\Delta\ell\,\theta_j-\phi_0)$ and $e_k(c)$ is the sum
of the products of $k$ different~$c_j$ ($e_0\equiv1$). In particular,
for two photons, this gives:
$g^{(2)}_{\mathrm P}(\theta_1,\theta_2)=1+2a_0^2\cos(\Delta\ell\,\Delta\theta)$,
$g^{(2)}_{\mathrm S}(\theta_1,\theta_2)=[1+\frac\pi4(c_1+c_2)+\frac23c_1c_2]/[(1+\frac\pi4c_1)(1+\frac\pi4c_2)]$ and
$g^{(2)}_{\mathrm{PS}}(\theta_1,\theta_2)=1+\tfrac13\cos(\Delta\ell\,\Delta\theta)$,
while the product
$g^{(2)}_{\mathrm{IPS}}=\frac32g^{(2)}_{\mathrm{PS}}$ is
Eq.~(\ref{eq:0SlD2}), i.e., Pearson's spurious correlations: all
confounding together factors produce thermal bunching.

\begin{figure*}[tb]
  \centering
  \includegraphics[width=.75\textwidth]{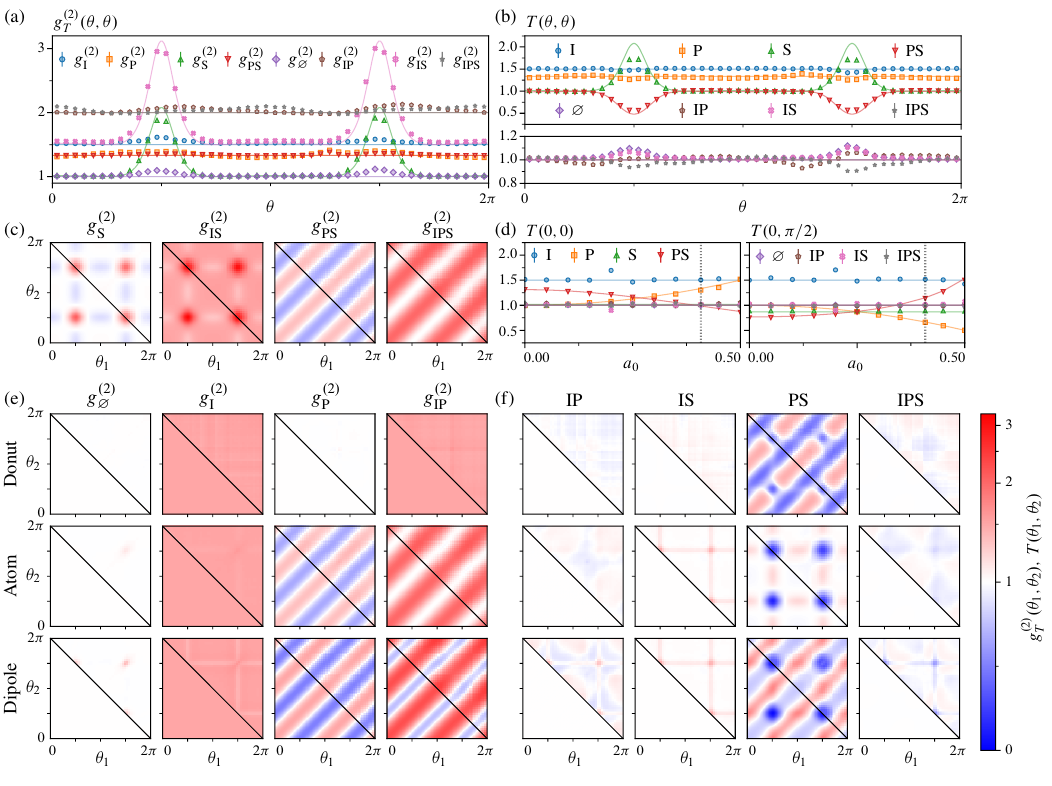}%
  \caption{Coalitions of the confounders of two balanced thermal
    vortices ($\Delta\ell=2$). Left: the eight correlators
    $g^{(2)}_T(\theta_1,\theta_2)$; right: their
    dividends~$T$. (a,~b)~Along the coincidences
    $\theta_1=\theta_2=\theta$, for the atom, from experiment
    (symbols) and theory (lines); the lower part of~(b) magnifies the
    dividends that are ideally~$1$ but whose distortion can be
    explained by the coarseness of stratification. (c) S, IS, PS
    and~IPS, where the shape fluctuates, the last
    being thermal light itself, Eq.~(\ref{eq:0SlD2}). (d)~The
    dividends at the lobe, $T(0,0)$, and for the lobe--waist pair,
    $T(0,\pi/2)$, against the frozen shape~$a_0$ (dotted line: the
    atom). (e) $\varnothing$, I, P and~IP with the shape frozen at the
    donut ($a_0=0$), the atom ($a_0=1/\sqrt6$) and the dipole
    ($a_0=\tfrac12$). (f)~The dividends IP, IS, PS and~IPS for the
    same shapes, I, P and~S being the correlators themselves. In each
    map, the experiment is above the diagonal and the theory,
    Eq.~(\ref{eq:0hcmv}), below. White is~$1$, red is above and blue
    below. }
  \label{fig:0iGnv}
\end{figure*}

The fluctuation most often associated with HBT are intensity
fluctuations. This was the one considered by Purcell~\cite{purcell56a}
for a single mode to explain the two-photon HBT result. This roots the
effect as the variance of a stochastic
field~$g^{(2)}_{\mathrm
  I}=\mathbb{E}[\mathscr{I}^2]/\mathbb{E}[\mathscr{I}]^2$, with
$g^{(2)}_T-1$ for $n=2$ in Eq.~(\ref{eq:0hidi}) indeed simply the
covariance from shot to shot of $I(\theta_1)$ and $I(\theta_2)$,
normalized by their means.  In our bimodal case, this fluctuation
alone leads to $g^{(2)}_{\mathrm I}=3/2$ from the variance of the
$\Gamma(2)$ distribution, which is the well-known two-photon thermal
bunching for, e.g., polarization~\cite{wolf60a}. Azimuthal
correlations are less trivial, being ruled by both the fluctuations of
the phase P and the shape S of the dipole.  The phase is spontaneously
symmetry broken upon each measurement, while the shape ranges from an
exact, full-contrast two-lobe shape to a phase-invariant donut,
cf.~Fig.~\ref{fig:0iKNK}(b).

We can now selectively remove and/or combine those confounders, and
see how fluctuations of the ensemble result in new correlations.  Even
if the confounding factors fluctuate independently, they can manifest
synergies whereby the presence of one magnifies or suppresses the
effect of another. Quantifying intricate combined effects from various
contributions has been a problem studied in game theory, for instance
with so-called Shapley values~\cite{shapley53a}, which attribute to
each agent (or ``player'', in the language of game theory) of a
``coalition''~$T\subseteq\{\mathrm I,\mathrm P,\mathrm S\}$ of
confounders, a worth of its contribution, taking into account its
synergistic or detrimental effect on other agents. For instance,
intensity fluctuations factorize~for balanced modes, and are thus a
``dummy player'', which contribute their degree of correlation to
the grand total, but independently of the other confounding
factors. Phase and shape, on the other hand, influence each other.  A
useful tool to describe this for our purpose are the Harsanyi
dividends~\cite{harsanyi63a}, which quantify the surplus that a
coalition of players brings in a cooperative game.  For a coalition
$T\subseteq\{\mathrm I,\mathrm P,\mathrm S\}$ of confounders, we
attribute a worth $u(T)\equiv\ln g^{(n)}_T$ for the correlator
$g^{(n)}_T$ when only the confounders in~$T$ fluctuate. The logarithm
is used because thermal correlations have the character of a
multiplicative game.  The Harsanyi dividend~$m(T)$ is then introduced
as what~$T$ is worth beyond the dividends of all its sub-coalitions,
i.e., what is specific to its contribution. For a single confounder,
e.g., the phase, this is the whole worth: $m(\mathrm P)=u(\mathrm
P)$. For two confounders, e.g., the phase and the shape, this is what
they are worth together minus what each is worth alone,
$m(\mathrm{PS})=u(\mathrm{PS})-m(\mathrm P)-m(\mathrm S)$, i.e., their
synergy, which is zero if neither changes the effect of the other, and
otherwise reinforces their combined effect if $m(\mathrm{PS})$ has the
same sign as $m(\mathrm P)+m(\mathrm S)$ (regardless of whether~P
and~S work together, considering only their net effect). If the signs
of $m(\mathrm{P})+m(\mathrm{S})$ and of $m(\mathrm{PS})$ are
different, then the synergy opposes their net independent
contributions. There are many possibilities, reflecting the
richness of how coalitions can impact a collaboration.  The dividends
of all the coalitions contained in~$T$, including itself, therefore
add up to its worth, $u(T)=\sum_{U\subseteq T}m(U)$ or, for the
correlators themselves, $g^{(n)}_T=\prod_{U\subseteq T}e^{m(U)}$. We
write each factor~$e^{m(T)}$ with the letters of its coalition, e.g.,
$\mathrm{PS}\equiv
e^{m(\mathrm{PS})}=g^{(n)}_{\mathrm{PS}}/(g^{(n)}_{\mathrm
  P}\,g^{(n)}_{\mathrm S})$, and in general,
$e^{m(T)}=\prod_{U\subseteq T}\bigl[g^{(n)}_U\bigr]^{(-1)^{|T|-|U|}}$.
Here, $|T|$ is the number of confounders in~$T$.  This brings us to
the following expressions for the $n$-th order azimuthal correlations
in the presence of the confounders named in the subscripts:
$g^{(n)}_\varnothing=1$, $g^{(n)}_{\mathrm I}=\mathrm{I}$,
$g^{(n)}_{\mathrm P}=\mathrm{P}$, $g^{(n)}_{\mathrm S}=\mathrm{S}$,
$g^{(n)}_{\mathrm{PS}}=\mathrm{P}{\cdot}\mathrm{S}{\cdot}\mathrm{PS}$,
$g^{(n)}_{\mathrm{IP}}=\mathrm{I}{\cdot}\mathrm{P}{\cdot}\mathrm{IP}$,
$g^{(n)}_{\mathrm{IS}}=\mathrm{I}{\cdot}\mathrm{S}{\cdot}\mathrm{IS}$
and
$g^{(n)}_{\mathrm{IPS}}=\mathrm{I}{\cdot}\mathrm{P}{\cdot}\mathrm{S}{\cdot}\mathrm{PS}{\cdot}\mathrm{IP}{\cdot}\mathrm{IS}{\cdot}\mathrm{IPS}$. These
expressions provide the full picture of the AHBT. Removing a
confounder removes all the dividends that carry its letter: the
correlator is the product of those that are left. For instance, for
two photons of thermal vortices~$\ell=\pm1$, with the dipole
($a_0=\frac12$) as frozen shape and its lobe at~$\theta=0$ as frozen
phase, the autocorrelation and the perpendicular cross-correlation
follow from coalitions of the statistical confounders as:
\begin{equation}
  \label{eq:0iIOO}
  \begin{array}{@{}r@{}c@{\mkern1mu\cdot\mkern1mu}c@{\mkern1mu\cdot\mkern1mu}c@{\mkern1mu\cdot\mkern1mu}c@{\mkern1mu\cdot\mkern1mu}c@{\mkern1mu\cdot\mkern1mu}c@{\mkern1mu\cdot\mkern1mu}c@{}l@{}}
    g^{(2)}_{\mathrm{IPS}}(0,0)={}
    &\thinbrace{\vphantom{\tfrac{\pi^2}2}\tfrac32}^{\mathrm{I}}
    &\thinbrace{\vphantom{\tfrac{\pi^2}2}\tfrac32}^{\mathrm{P}}
    &\thinbrace{\vphantom{\tfrac{\pi^2}2}\tfrac{8(10+3\pi)}{3(4+\pi)^2}}^{\mathrm{S}}
    &\thinbrace{\vphantom{\tfrac{\pi^2}2}\tfrac{(4+\pi)^2}{3(10+3\pi)}}^{\mathrm{PS}}
    &\thinbrace{\vphantom{\tfrac{\pi^2}2}1}^{\mathrm{IP}}
    &\thinbrace{\vphantom{\tfrac{\pi^2}2}1}^{\mathrm{IS}}
    &\thinbrace{\vphantom{\tfrac{\pi^2}2}1}^{\mathrm{IPS}}
    &{}=2\,,\\[4pt]
    g^{(2)}_{\mathrm{IPS}}(0,\tfrac\pi2)={}
    &\tfrac32&\tfrac12&\tfrac{16}{3(16-\pi^2)}&\tfrac{16-\pi^2}4&1&1&1
    &{}=1\,,
  \end{array}
\end{equation}
i.e., numerically, for auto/cross-correlations:
\begin{equation}
  \label{eq:0iOz8}
  \hspace{-5pt}g^{(2)}_{\mathrm{IPS}}\mkern-2.5mu=\mkern-2.5mu
  \thinbrace{\vphantom{\tfrac12}1.5}^{\mathrm{I}}\mkern-3mu\vcenter{\hbox{$\scriptstyle\times$}}\mkern-3mu
  \thinbrace{\vphantom{\tfrac12}1.5/0.5}^{\mathrm{P}}\mkern-3mu\vcenter{\hbox{$\scriptstyle\times$}}\mkern-3mu
  \thinbrace{\vphantom{\tfrac12}1.016/0.870}^{\mathrm{S}}\mkern-3mu\vcenter{\hbox{$\scriptstyle\times$}}\mkern-3mu
  \thinbrace{\vphantom{\tfrac12}0.875/1.533}^{\mathrm{PS}}\mkern-2.5mu=\mkern-2.5mu2/1\,.
\end{equation}
One can see how, while the phase~P and shape~S create correlations on
their own, namely, bunching in autocorrelations and antibunching in
cross-correlations, this is in excess and their coalition~PS opposes
P$\cdot$S in both cases, without which bunching would be $2.29$
at~$\theta=0$ rather than the thermal~$2$ and antibunching would be
$0.65$ instead of the uncorrelated~$1$. The particular shape
$a_0=1/\sqrt6$---known as the atom---provides the same two- and
three-photon correlations as the whole thermal
ensemble~\cite{arXiv_spiliotis26a}. The atom sets a threshold from
which (for two and three photons) the synergy always opposes the phase
and the shape wherever these act in the same direction, as in
Eq.~(\ref{eq:0iIOO}), while for $a_0<1/\sqrt6$ it can also reinforce
them, e.g., for perpendicular cross-correlations with $a_0=\frac14$.
All the combinations~of~Eq.~(\ref{eq:0hcmv}) can be measured
experimentally by removing confounders
accordingly~\cite{arXiv_spiliotis26a} (End Matter~\ref{sec:0mRGQ}).
We carried out this program with $7000$ frames of two balanced
pseudothermal vortices, $\ell=\pm1$, and show in Fig.~\ref{fig:0iGnv}
the Glauber correlators~$g^{(2)}_T$ of the eight coalitions, on the
left, and the dividends that they factorize into, on the right
(dividends reduce to correlators for a single confounder so those maps
are not repeated), together with the theory, Eq.~(\ref{eq:0hcmv}), on
the maps' lower-left triangle. These are shown along the coincidence
line~$\theta_1=\theta_2$ for the atom in panels~(a,~b), and over the
whole plane $(\theta_1,\theta_2)$ with the shape fluctuating~(c) or
frozen~(e,~f), in which case three shapes (donut/atom/dipole) are
selected, while the dividends as a function of the shape are shown
in~(d). The AHBT is thus ruled by a complex coalition of the phase and
shape heterogeneities.

\begin{figure}[tb]
  \centering
  \includegraphics[width=\linewidth]{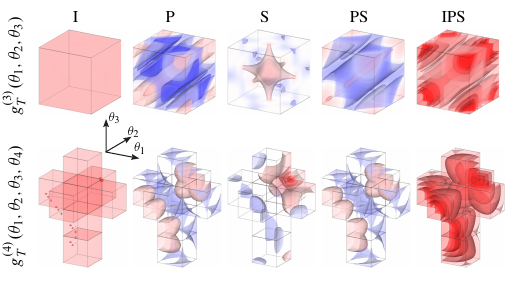}
  \caption{The multiphoton dividends I, P, S (those are also Glauber
    correlators) and~PS, with the shape frozen at the dipole, and the
    thermal correlator
    $g^{(n)}_{\mathrm{IPS}}(\theta_1,\cdots,\theta_n)$ that they
    multiply into, for~$n=3$ (top) and~$n=4$ (bottom), over
    $[0,\pi]^3$ and $[0,\pi/2]^4$. The four-photon correlations are
    shown on the cross of eight cubes into which the tesseract of the
    four angles unfolds. An animation is provided as Supplemental
    Material~\cite{supvideo}. Red is above~$1$ and blue below. Only
    the experiment is shown but deviations from theory are
    no longer discernible in such dimensions.}
  \label{fig:0it6w}
\end{figure}

The same principle holds for any number of photons, as shown in
Fig.~\ref{fig:0it6w} for three and four photons, where I still lifts
the correlations uniformly, P carves multiphoton fringes while S
raises peaks at the nodes, but now in higher-dimensional correlation
spaces so the landscapes soon defy representation~\cite{supvideo}. New
qualitative features emerge, e.g., for~$n=4$, two atoms are required:
while up to three photons, the fringes only depend on the difference
$\theta_i-\theta_j$ of two angles [$D_1$ in Eq.~(\ref{eq:0hcmv})],
four photons also give fringes in
$\theta_i+\theta_j-\theta_k-\theta_l$, two angles against two ($D_2$),
weighted by the fourth moment of the contrast, $m_4\neq m_2^2$, which
a single atom cannot provide. Still more shapes are needed for higher
photon numbers (two up to seven photons, three up to eleven, etc.). For
unbalanced modes, i.e., with a vortex more populated (on average) than
the other, new coalitions also emerge, namely $\mathrm{IS}\neq1$~and
$\mathrm{IPS}\neq1$ (End Matter~\ref{sec:0gZn1}). Further analysis of
such multiphoton statistical properties and their possible use for
imaging or other applications is beyond the scope of our Letter, which
stops at their full theoretical treatment.

In conclusion, we have provided a comprehensive description of the
AHBT (azimuthal Hanbury Brown--Twiss effect)---or angular correlations
of thermal vortices---but as a particular case of a general way to
look at multiphoton correlations of classical light, namely, as a
result of spurious correlations that arise from the statistical
treatment of heterogeneous data produced from typically a variety of
confounding factors. This results in coalitions exhibiting synergies.
Seizing control of those confounding factors, one can alter the
magnitude and even the nature of the correlations, until all
confounding factors are removed in which case the fluctuating light is
no longer correlated, and becomes what Glauber defined as coherent
to all orders,~$g^{(n)}_\varnothing=1$. This understanding invites a
plethora of immediate follow-ups, such as a dynamical study of
correlations, consider the interdependence of the confounders that are
independent in single shots, a study of quantum-correlated sources,
stripping out the confounders to isolate the genuine quantum resources
and characterize them naked, implement synthetic confounders to
heterogenize the data in engineered ways, e.g., for the azimuthal HBT
version, with multi-modes, special shapes and/or orbital angular
momentum confounders by varying their nature from shot to shot, which
is easy with the SLM, among others.

\begin{acknowledgments}
\textit{Acknowledgments}---Drs.~Joaquin Guimbao Gaspar and Francesca Marchetti have not contributed to this work, although it involves an expression [Eq.~(\ref{eq:0SlD2})] which has once been shown to them. This work is part of the HEISINGBERG ``Spatial Quantum Optical Annealer for Spin Hamiltonians'' EU Research and Innovation Project under Grant Agreement No. 101114978. P.G.S. acknowledges support from the Innovation Program for Quantum Science and Technology (2023ZD0300300), the Innovation Resource Allocation of Westlake University-Zhejiang Provincial Natural Science Foundation of China under Grant No. XHD24A2401, and the Westlake University project No. 102510036022301.
\end{acknowledgments}

\bibliographystyle{naturemag}
\bibliography{sci,arXiv,Books,AHBTlocal}

\section*{End Matter}
\setcounter{secnumdepth}{2}
\makeatletter\def\p@subsection{}\makeatother

\subsection{Pearson et al. spurious correlations}\label{sec:0myAN}

Let $n$~detectors count $x_{k1},\dots,x_{kn}$ photons in the
frame~$k$, out of $N$~frames, so that Glauber's
correlator~\cite{glauber63b} reads
$g^{(n)}\equiv\langle\prod_jx_j\rangle/\prod_j\langle x_j\rangle$,
with~$\langle\cdot\rangle$ the average over the frames. Sorting them
into sub-groups~$i$ of $N_i$~frames, with~$\langle\cdot\rangle_i$ the
average and
$g^{(n)}_i\equiv\langle\prod_jx_j\rangle_i/\prod_j\langle
x_j\rangle_i$ the correlator of the sub-group~$i$ alone, each frame is
in one sub-group, hence
\begin{equation}
  \label{eq:0mVK3}
  \sum_k\prod_jx_{kj}=\sum_iN_i\langle{\textstyle\prod_j}x_j\rangle_i=\sum_iN_i\,g^{(n)}_i\prod_j\langle x_j\rangle_i\,,
\end{equation}
which, divided by~$N\prod_j\langle x_j\rangle$, is
$g^{(n)}=\sum_iW_ig^{(n)}_i$, i.e., Eq.~(\ref{eq:0lASF}), for any
light and any sorting. Pearson \emph{et al.}~\cite{pearson99a} derived
it for two ``detectors'' (organs in their case). With $m_i$ and~$m'_i$
($M$ and~$M'$) their mean counts in the sub-group~$i$ (in all the
frames) and $\sigma_i$, $\sigma'_i$ ($\Sigma$ and~$\Sigma'$) the
respective standard deviations, they find for the correlation~$R$ of the whole ensemble,  splitting the term with correlations~$r_i$ from
the rest: %
\begin{equation}
  \label{eq:0mh3A}
    R\Sigma\Sigma'N=\sum_iN_i\bigl\{\sigma_i\sigma'_ir_i+(m_i-M)(m'_i-M')\bigr\}\,,
\end{equation}
which is their Proposition~VI, where the first term is the correlation
inside the sub-groups and the second one ``\emph{a measure of the
  spurious correlation produced by making a mixture of uncorrelated
  materials}''. In our notation, $g^{(2)}-1=R\Sigma\Sigma'/(MM')$.
For $n$~detectors, the spurious term generalizes to
  \begin{equation}
    \label{eq:0mofp}
    \sum_iW_i-1=\sum_{\substack{B\subseteq\{1,\dots,n\}\\|B|\ge2}}\;\sum_i\frac{N_i}N\prod_{j\in B}\delta_{ij}\,,
  \end{equation}
  with
  $\delta_{ij}\equiv(\langle x_j\rangle_i-\langle x_j\rangle)/\langle
  x_j\rangle$, where the terms of a single detector vanish since
  $\sum_i\frac{N_i}N\delta_{ij}=0$. That is to say, spurious
  correlations arise from every selection of two detectors or more:
  one, four and eleven of them for $n=2$, $3$ and~$4$, respectively.

\subsection{Fluctuations of thermal light}\label{sec:0mwID}

The simplest description of thermal light is that of chaotic
fluctuations. In the Glauber--Sudarshan representation
$P(\alpha_1,\alpha_2)$ in the basis of coherent states, the thermal
state fluctuates as a Gaussian centred on the origin in the complex
plane with coherent amplitudes~$\alpha_i$ for each vortex. For the
balanced case~$n_1=n_2$ of equal mean
populations~$n_i\equiv\langle|\alpha_i|^2\rangle$, the intensity
$\mathscr{I}\equiv|\alpha_1|^2+|\alpha_2|^2$ is independent of the
balance $t\equiv|\alpha_1|^{2}/\mathscr{I}$ of the two modes, which
sets the contrast~$a=\sqrt{t(1-t)}$. In this case,
$P(\alpha_1,\alpha_2)\,d^2\alpha_1d^2\alpha_2=f(\mathscr{I})T(t)\Phi(\phi)\,d\mathscr{I}\,dt\,d\phi$,
the global phase being integrated out, where
$\mathscr{I}\sim\Gamma(2)$, the gamma distribution (sum of two
exponentials, i.e., thermal distributions for each mode) and
$t\sim\mathscr{U}(0,1)$, the uniform distribution over $[0,1]$. The
phase~$\phi=\arg(\alpha_1\alpha_2^*)$ is independent of both and
uniformly distributed over $\lbrack0,2\pi\lbrack$, i.e.,
$\Phi(\phi)=1/(2\pi)$. In the unbalanced case, $n_1\neq n_2$, the
Gaussian
$P(\alpha_1,\alpha_2)\propto\exp\{-\mathscr{I}[t/n_1+(1-t)/n_2]\}$
no longer factorizes and ties the shape and intensity together,
so that the balance is no longer uniform and reduces the contrast as
it leans more towards the brighter mode.  Only the phase remains
independent.

The orthodox way to compute correlations, here for balanced modes, is
through the density matrix
$\hat\rho^{(2)}=2n_1^2\sum_{k=0}^2\ketbra{k,2-k}{k,2-k}$ for the pair
(with $k$~photons in one mode and $2-k$ in the other) and
$\hat\rho^{(1)}=n_1\sum_\ell\ketbra{\ell}{\ell}$ for one photon, in
which case $g^{(2)}(\theta_1,\theta_2)$ is computed as
$\bra{\theta_1,\theta_2}\hat\rho^{(2)}\ket{\theta_1,\theta_2}\big/
\bigl(\bra{\theta_1}\hat\rho^{(1)}\ket{\theta_1}
\bra{\theta_2}\hat\rho^{(1)}\ket{\theta_2}\bigr)$, where~$\ket{\ell}$
is the state of one photon in the mode~$\ell=\pm1$, i.e.,
$\braket{\theta}{\ell}=e^{i\ell\theta}/\sqrt{2\pi}$, the radial
profile being common to both modes. This gives Eq.~(\ref{eq:0SlD2})
while remaining agnostic as to the underlying mechanism which we have
unravelled for classical light.

\subsection{Experimental details}\label{sec:0mRGQ}
\emph{Setup.---}The light of a continuous-wave laser (Toptica iBeam
smart, $\lambda=810$\,nm) is spatially filtered by a
polarization-maintaining single-mode fiber, collimated
by an $f=36$\,mm~fiber collimator, polarized horizontally by a half-wave
plate and a polarizing beamsplitter, and expanded by a Keplerian telescope
($f_1=6.5$, $f_2=400$\,mm) to cover the full screen of a
phase-only SLM (Hamamatsu X15213-02), which displays one hologram per frame.
A lens ($f_3=500$\,mm) forms the Fourier transform of the field on a
qCMOS camera (Hamamatsu ORCA-Quest),
which records a single shot of each hologram, in the normal area
mode given the high number of counts. Optical aberrations are
compensated beforehand by spatial frequency
multiplexing~\cite{karavelas26}.

\emph{Encoding.---}The field to generate is the sum
$U=\sum_\ell\alpha_\ell u_\ell$ of the modes~$u_\ell=e^{i\ell\theta}$ with their thermal
amplitudes~$\alpha_\ell$. Its amplitude and phase both vary across the
SLM, which only controls the phase. Following Bolduc \emph{et
al.}~\cite{bolduc13a}, who build on Ref.~\cite{davis99a}, we encode~$U$
in a blazed grating, whose local depth sets how much light goes to the
first diffraction order, i.e., the amplitude, and whose local shift sets
the phase. The first order, separated from the others at the focal plane,
then carries~$U$. As the modes are added as fields in the same hologram and the
lens acts linearly, the camera records their interference.

\emph{Modes.---}For $M=2$, we use ordinary vortices~\cite{allen92a} with~$\ell=\pm1$, whose rings are identical.
For~$M>2$, we use perfect vortices~\cite{ostrovsky13a},
$u_\ell e^{2\pi i\kappa r}$, where the axicon phase of
frequency~$\kappa$ brings all the charges, including~$\ell=0$, to nearly
the same ring after the lens~\cite{vaity15a}. 

\emph{Removing the confounders.---}For each experimental frame $i$, the intensity $I_{i}$, contrast $a_{i}$, and phase $\phi_{i}$ are obtained by a least-squares fit of its angular intensity profile, $I_{i} \left[ 1 + 2 a_{i} \cos \left( \Delta\ell \theta - \phi_{i} \right) \right]$. The three confounders can then be removed independently of each other as follows:
\begin{itemize}
  \item The intensity confounder $\mathrm{I}$ can be removed in two ways: Poisson-sampling each frame and keeping only a randomly selected number of photons, or by normalising each frame's angular profile by its own mean, so that each frame has the same total intensity. We use the second method so as to retain the entire angular distribution.

  \item The phase confounder $\mathrm{P}$ can be removed by rotating each frame to a fixed phase so that all frames are aligned, with $\phi_{i} \rightarrow \phi_{0} = 0$.

  \item The shape confounder $\mathrm{S}$ can be removed by stratifying frames whose contrast falls within a narrow window $\left| a_{i} - a_{0} \right| \leq a_{\mathrm{tol}}$. For this work we consider the cases $a_{0} = 0$ (donut), $\sqrt{1/6}$ (atom), and $0.5$ (dipole), with a tolerance $a_{\mathrm{tol}} = 0.025$. Out of the $7000$ balanced frames, this leaves $20$ for the donut, $966$ for the atom, and $2045$ for the dipole.
\end{itemize}

With all confounders removed, the correlation $g^{(2)}_{\varnothing}$
should be unity for all angle combinations. For the experimental data,
this is largely the case except when photons are detected at the nodes
$\theta = \pi / 2$ and $\theta = 3\pi / 2$. For the ideal dipole there
should be no light at the nodes, but a weak residual signal remains in
the experimental frames, which varies from frame to frame. These small
fluctuations are then magnified at the nodes, leading to the increased
bunching at the nodes in $g^{(2)}_{\varnothing}$ of
Fig.~\ref{fig:0iGnv}(e) for the atom and the dipole. As the dividends
are dependent on $g^{(2)}_{\varnothing}$, this excess carries through
as can be seen in Fig.~\ref{fig:0iGnv}(f).

\subsection{More coalitions with unbalanced populations}\label{sec:0gZn1}

\begin{figure}[tb]
  \centering
  \includegraphics[width=\linewidth]{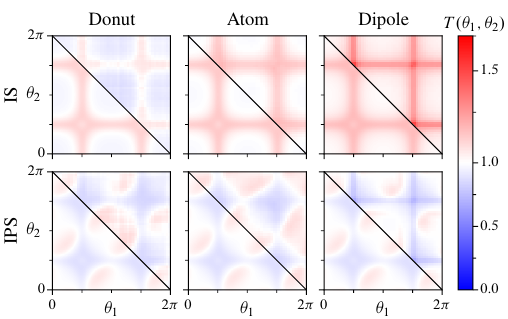}
  \caption{The dividends IS (top) and~IPS (bottom) exhibiting
    coalitions with the intensity for unbalanced
    populations~($\varrho=2$), including three-confounder coalitions,
    shown for the shape frozen at the donut, the atom and the dipole
    from left to right. The experiment is above the diagonal and the
    theory below.}
  \label{fig:0ilK6}
\end{figure}

Additional coalitions can appear in more general cases, e.g.,
for unbalanced mean populations $n_1\neq n_2$ of the two vortices, of ratio
$\varrho\equiv n_2/n_1$. The $P$ function then no longer factorizes as
$f(\mathscr{I})T(t)\Phi(\phi)$: the balance has the law
$T(t)=\varrho/[1+(\varrho-1)t]^2$ and, for a given~$t$, $\mathscr{I}$ is still
$\Gamma(2)$ distributed but with a mean that depends on~$t$, while the
phase remains independent and uniform. Removing the intensity
confounder, the correlators in which the intensity
does not fluctuate keep the form of Eq.~(\ref{eq:0hcmv}), namely,
$\mathrm P=1+2a_0^2\cos(\Delta\ell\,\Delta\theta)$, S and
$g^{(2)}_{\mathrm{PS}}=1+2m_2\cos(\Delta\ell\,\Delta\theta)$, with the
moments of the contrast now
\begin{equation}
  \label{eq:0gOjx}
  m_1=\frac{\pi\sqrt \varrho}{2(1+\sqrt \varrho)^2}\,,\quad
  m_2=\frac{\varrho[(1+\varrho)\ln \varrho-2(\varrho-1)]}{(\varrho-1)^3}\,,
\end{equation}
that is, $\pi/8$ and $1/6$ at $\varrho=1$. The intensity, however, is no
longer a dummy player. A stratum of contrast~$a_0$ gathers the two
balances $t_\pm=\frac12(1\pm\sqrt{1-4a_0^2})$, which do not have the
same mean intensity, so that
\begin{equation}
  \label{eq:0ghsf}
  \mathrm I=\frac32\left[1+\frac{\epsilon^2(1-\epsilon^2)^2}{(1+3\epsilon^2)^2}\right],\quad
  \epsilon\equiv\frac{1-\varrho}{1+\varrho}\sqrt{1-4a_0^2}\,,
\end{equation}
depends on the stratum, between $3/2$, for the dipole as for balanced
modes, and $1+1/\sqrt3$. Moreover, the frames as recorded weight each shape
by its intensity:
\begin{multline}
  \label{eq:0gnXg}
  g^{(2)}_{\mathrm{IS}}=\Bigl[8(1+\varrho+\varrho^2)+3\pi\sqrt \varrho\,(1+\varrho)\,e_1(c)\\
  {}+16\varrho\,e_2(c)\Bigr]\Big/\prod_j\bigl[2(1+\varrho)+\pi\sqrt \varrho\,c_j\bigr]\,,
\end{multline}
while $g^{(2)}_{\mathrm{IPS}}$ is $1+|\gamma(\Delta\theta)|^2$, i.e.,
$1+[1+\varrho^2+2\varrho\cos(\Delta\ell\,\Delta\theta)]/(1+\varrho)^2$. Since the phase
stays independent of the two other confounders,
$g^{(2)}_{\mathrm{IP}}=\mathrm I\cdot\mathrm P$ and $\mathrm{IP}=1$
for every~$\varrho$, but IS and IPS are no longer unity:
\begin{equation}
  \label{eq:0gsjQ}
  \mathrm{IS}=\frac{g^{(2)}_{\mathrm{IS}}}{\mathrm I\cdot\mathrm S}\,,\qquad
  \mathrm{IPS}=\frac{g^{(2)}_{\mathrm{IPS}}\,\mathrm S}{g^{(2)}_{\mathrm{IS}}\,g^{(2)}_{\mathrm{PS}}}\,,
\end{equation}
the latter being the same for all strata. For $\varrho=2$ and the dipole
stratum, two photons on a waist have $\mathrm{IS}=1.12$ and
$\mathrm{IPS}=0.90$, against $1.01$ and $1.00$ on a lobe. We have
measured this effect in Fig.~\ref{fig:0ilK6} which again shows an
excellent agreement with theory.

\end{document}